\documentclass[%
 reprint,
 amsmath,amssymb,
 aps,
 prl,
 floatfix,
]{revtex4-2}

\usepackage{graphicx}
\usepackage{dcolumn}
\usepackage{bm}
\usepackage[hidelinks]{hyperref}

\newcommand{\bk}{\beta_k}
\newcommand{\bw}{\beta_\omega}
\graphicspath{{figures/}}

\begin{document}

\title{Hidden wave turbulence of a fragmenting fluid interface}

\author{Saini Jatin Rao}
\author{Akhil Aravind}
\author{Akarsh Choudhary}
\author{Saptarshi Basu}
 \email{sbasu@iisc.ac.in}
\affiliation{%
 Department of Mechanical Engineering, Indian Institute of Science, Bengaluru 560012, India
}%


\begin{abstract}
Whether a liquid interface fragmenting under strong aerodynamic forcing is turbulent remains unclear. The edge of liquid jets fragmented by blast waves (Weber number $We \sim 10^{3}-10^{5}$) reveals two components. Sparse shock-like jumps, formed by interface steepening and folding, set $k^{-2}$ wavenumber spectra and Burgers-like intermittency. Between them, the interface is nearly Gaussian and relaxes toward the capillary Kolmogorov--Zakharov spectrum $k^{-15/4}$, with intrinsic frequency spectra that follow capillary dispersion. Capillary wave turbulence may therefore persist beneath catastrophic fragmentation.
\end{abstract}

\maketitle

When a strong airflow sweeps over a liquid, the interface is driven away from a smooth state and deforms over a large range of scales, folds into lobes, sheets and ligaments, and disintegrates into droplets. Such catastrophic breakup \cite{ranger_nicholls_1969,theofanous_aerobreakup_2011,sharma_shock_2021} is a violent form of aerodynamic fragmentation that produces sprays and droplets in many scenarios \cite{villermaux_fragmentation_2007,eggers_physics_2008,rao_secondary_2026}. Its multiscale and seemingly random dynamics have long invited comparison with turbulence, through cascades of fragment sizes \cite{rao_selfsimilar_2025} and statistics of the deformed interface \cite{ling_twophase_2019}, including those induced by turbulence beneath a free surface \cite{ruth_coletti_2024}. Whether the interface itself obeys a theory of turbulence, and which one, has not been adequately established.

Interfacial waves or deformations provide a natural reference. Weakly nonlinear waves exchange energy through resonant interactions and develop the Kolmogorov--Zakharov (KZ) spectra of wave turbulence; for capillary waves, the spectra of the surface elevation in wavenumber $k$ and angular frequency $\omega$ are $E(k)\propto k^{-15/4}$ and $E(\omega)\propto\omega^{-17/6}$ \cite{zakharov_capillary_1967,zakharov_kolmogorov_1992,nazarenko_wave_2011,newell_wave_2011}, as confirmed by experiments \cite{falcon_gravity_2007,herbert_2010,berhanu_space_2013,falcon_experiments_2022} and simulations \cite{pan_capillary_2014,deike_capillary_2014}. As the waves steepen, coherent singular structures such as sharp crests, cusps and shock-like fronts appear, impose their own spectra and render the statistics intermittent \cite{phillips_equilibrium_1958,newell_rough_1992,biven_breakdown_2001,newell_intermittency_2001,kuznetsov_singularities_2004,falcon_intermittency_2007,falcon_origin_2010,ricard_shock_2023,kochurin_strong_2025}. A fragmenting interface lies at the extreme end of this range: it folds, overhangs and pinches off and a weak-turbulence description is not expected to hold. In this Letter, we show that it may still hold once the singularities are set apart. We consider the interface of a jet fragmented by a blast wave: it is a superposition of sparse jumps, which behave as the shocks of Burgers turbulence \cite{frisch_turbulence_1995,bec_burgers_2007}, and a smooth interface whose spatial and temporal spectra relax toward the capillary KZ laws. The smooth interface behaves alike for two liquids whose surface tensions differ by a factor of three, for laminar and turbulent jets, and over a large range of Weber numbers.

\textit{Experiments.} A vertical liquid jet of diameter $d=6$~mm issues coaxially below the open end of a wire-explosion-driven shock tube (Fig.~S1 \cite{SM}). The blast wave (Mach number 1.28--1.68) is followed by an airflow along the jet that decays within $\approx0.3$--0.45~ms \cite{rao_blast_2025}. We use water and Jet A (densities $\rho_l=998$ and 782~kg\,m$^{-3}$; surface tensions $\sigma=72$ and 23.4~mN\,m$^{-1}$), each at two flow rates that produce a turbulent jet (jet velocity $U_j\approx1.0$~m\,s$^{-1}$) and a laminar jet ($U_j\approx0.3$~m\,s$^{-1}$). The Weber number, based on the air behind the shock ($\rho_a,u_a$), spans $3.1\times10^{3}$--$2.1\times10^{4}$ for water and $9.4\times10^{3}$--$6.4\times10^{4}$ for Jet A (Table~S1 \cite{SM}, with the Reynolds numbers of the jets). Two orthogonal shadowgraph views (front (FV) and side (SV)) are recorded simultaneously at 75~kfps with 18.5~px\,mm$^{-1}$ on one side of the jet, with 4--6 runs per condition. Time $t=0$ is the instant at which the interface starts to interact with the airflow.

\begin{figure*}[t]
\includegraphics[width=\textwidth]{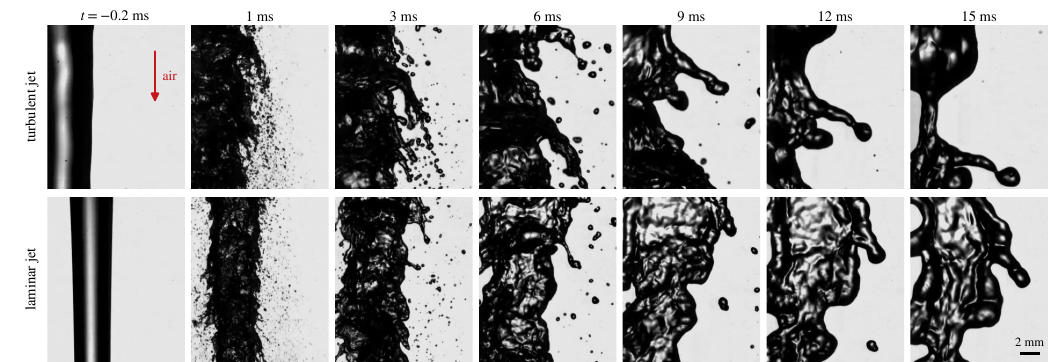}
\caption{\label{fig:breakup}Fragmentation of the turbulent (top) and laminar (bottom) water jets subjected to the same blast ($We=1.7\times10^{4}$), front view. The field of view covers one side of the jet; the airflow is directed downward along the jet.}
\end{figure*}

Figure~\ref{fig:breakup} shows the typical evolution of the interface. Within 1~ms, the airflow strips the jet into a corrugated interface. The corrugations then coarsen into lobes and ligaments that are drawn downstream and pinch off into droplets, while the interface between them smoothens.

\begin{figure}[t]
\includegraphics[width=\columnwidth]{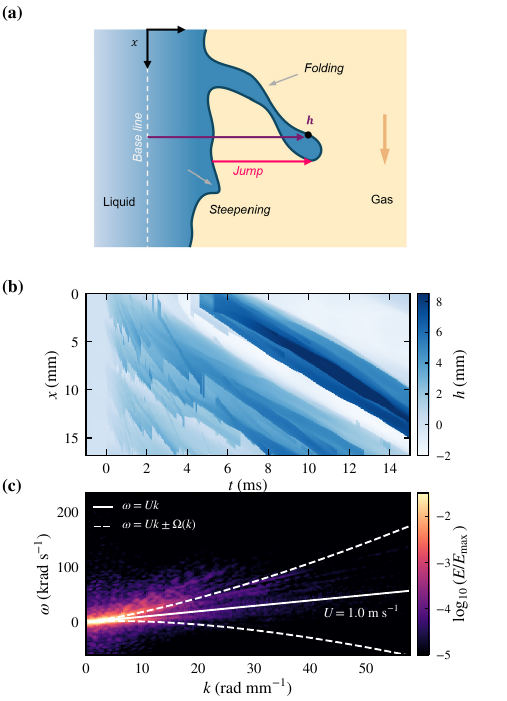}
\caption{\label{fig:method}(a) Definition of the interface elevation $h$: the distance from the undisturbed edge (base line) to the outermost liquid edge along each row $x$. Where a lobe folds over the surface beneath it, the outermost edge switches between neighboring rows from one structure to the other, producing a jump in $h$. (b) Interface elevation $h(x,t)$ of one run of the turbulent water jet at $We=1.1\times10^{4}$ (FV); $x$ runs downstream. (c) Space--time spectrum $E(k,\omega)$ of the laminar water jet at $We=6.6\times10^{3}$ (FV) in $3\le t\le6$~ms. Besides the advection line $\omega=Uk$ (solid; $U$ from the ridge), energy follows the upper Doppler-shifted capillary branch $\omega=Uk+\Omega(k)$, $\Omega^2=\sigma k^3/\rho_l$ (dashed).}
\end{figure}

\textit{Interfacial Elevation.} In every frame, the outermost liquid edge connected to the jet is located along each row $x$ (downstream), and its distance from the undisturbed edge defines the interface elevation $h(x,t)$ (Fig.~\ref{fig:method}(a,b)). Wherever a lobe or ligament overhangs, the outermost edge jumps abruptly from one structure to the other (Fig.~\ref{fig:method}(a)), and $h(x)$ takes a sawtooth form of gradual rises and abrupt drops, visible as the sharp edges of the bands in Fig.~\ref{fig:method}(b). We define a jump as a height difference greater than a threshold (3~px) between neighboring rows. The jumps separate smooth segments. Every statistic is computed for the raw elevation and for its smooth part, for which increments $\delta_rh=h(x+r)-h(x)$ are taken only within individual smooth segments and spectra are computed after replacing each jump by the local slope. Spectral exponents, $E(k)\propto k^{-\bk}$, are fitted between wavelengths of 10 and 60~px (0.54--3.24~mm). We focus on the window $6\le t\le9$~ms, when the interface is almost developed but not yet fully relaxed and has not yet shed most of its structures. The evolution over $3\le t\le15$~ms is discussed in the Supplemental Material \cite{SM}.

\begin{figure}[t]
\includegraphics[width=\columnwidth]{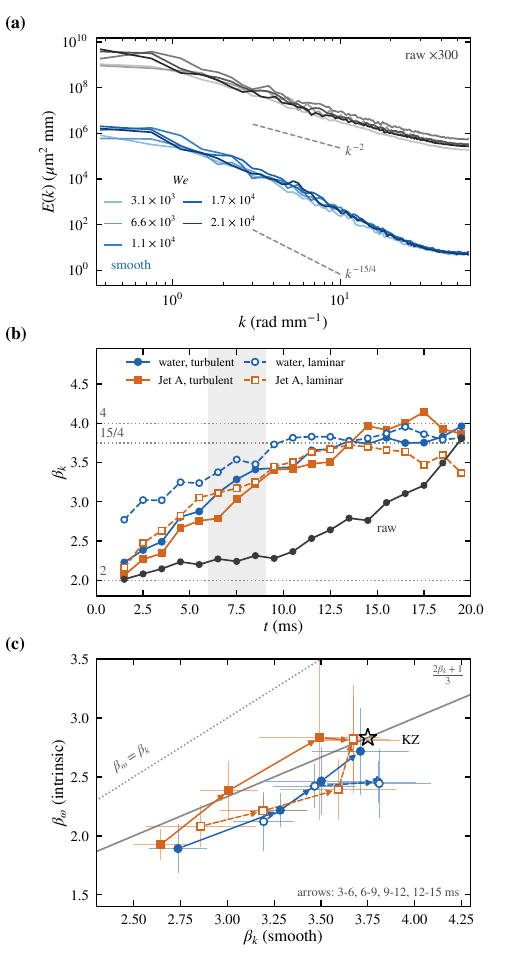}
\caption{\label{fig:spectra}(a) Spatial spectra of the turbulent water jet in $6\le t\le9$~ms (FV) for the five $We$ (light to dark: increasing $We$): raw ($\times300$, grey) and smooth part (blue). (b) $\bk$ of the smooth part in 1-ms bins for the four jets (mean over $We$ and views; blue: water, orange: Jet A; filled: turbulent, open: laminar) and of the raw interface of the turbulent water jet (grey); shaded: $6\le t\le9$~ms. (c) Intrinsic frequency exponent $\bw$, from $E(\Omega)=\sum_kE(k,\Omega+Uk)$ of the raw elevation, versus $\bk$ of the smooth part; each trajectory follows one jet through the 3-ms windows from $3\le t\le6$ to $12\le t\le15$~ms (bars: spread over $We$ and views). Solid line: capillary dispersion, $\bw=(2\bk+1)/3$; dotted: frozen pattern, $\bw=\bk$; star: capillary KZ.}
\end{figure}

\textit{Spectra.} The two components show up in the spectra. The raw spatial spectra follow $k^{-2}$ for all $We$ (Fig.~\ref{fig:spectra}(a)), corresponding to the spectrum of randomly placed steps \cite{kuznetsov_singularities_2004} (derivation in Sec.~S5 of \cite{SM}). Once the jumps are removed, the spectrum steepens. Its exponent depends on time rather than on $We$. $\bk$ of the smooth part rises from 2--2.8 shortly after the interaction to approximately the capillary KZ value of $15/4$ after 10--15~ms (Fig.~\ref{fig:spectra}(b)). All jets follow the same course, whereas the raw exponent of the turbulent water jet remains close to 2 until the jumps become sparse. This steepening is not an artifact, and changing the jump threshold marginally has a minimal effect on the slope \cite{SM}.

A spatial spectral exponent alone, however, is not enough for characterization. Capillary waves obey a dispersion relation, which ties the frequency exponent $\bw$, $E(\omega)\propto\omega^{-\bw}$, to the wavenumber exponent as $\bw=(2\bk+1)/3$, from $E(\omega)d\omega=E(k)dk$ with $\Omega^2=\sigma k^3/\rho_l$, where $\Omega$ is the angular frequency of a capillary wave of wavenumber $k$ in the frame of the liquid \cite{nazarenko_wave_2011}. Measuring $\bw$ requires caution, since the interface is advected due to aerodynamic shear and bulk jet velocity. In $6\le t\le9$~ms the ridge of the space--time spectrum $E(k,\omega)$ moves at $U\approx1.4$--$1.7\,U_j$ for the turbulent and $\approx3.7\,U_j$ for the laminar jets, and a probe at a fixed point records mainly this advection; the capillary branches open around the advection line (Fig.~\ref{fig:method}(c)). Indeed, the fixed-point spectrum of the smooth part has $\bw\approx\bk$, as expected for an advecting frozen pattern \cite{taylor_spectrum_1938, kuznetsov_singularities_2004, kochurin_strong_2025}. We therefore remove the Doppler shift wavenumber by wavenumber, as is standard for waves on a current \cite{peregrine_1976,martinblanco_kinematics_2026}: with $U(t)$ measured from the ridge of $E(k,\omega)$ \cite{young_radar_1985,smeltzer_2019}, each wavenumber row is shifted by $Uk$ and the rows are summed, $E(\Omega)=\sum_kE(k,\Omega+Uk)$, which gives the spectrum of the intrinsic frequency $\Omega=\omega-Uk$, i.e., in the frame moving with the surface \cite{narita_2010,wilczek_narita_2012,SM}. Like $E(k,\omega)$, $E(\Omega)$ is computed from the raw elevation: structures carried with the surface at $U$, the jumps included, collapse onto $\Omega\approx0$, below the fit range, but the jumps are not removed explicitly. In the plane of the two exponents $(\bk,\bw)$ (Fig.~\ref{fig:spectra}(c)), all jets lie well below the frozen-pattern line $\bw=\bk$ and move along the dispersion line toward the KZ point $(15/4,17/6)$. The turbulent jets and the laminar Jet A jet reach $\bw\approx2.7$--2.8, close to $17/6$, in $12\le t\le15$~ms, whereas the laminar water jet settles near 2.4.

\begin{figure*}[t]
\includegraphics[width=\textwidth]{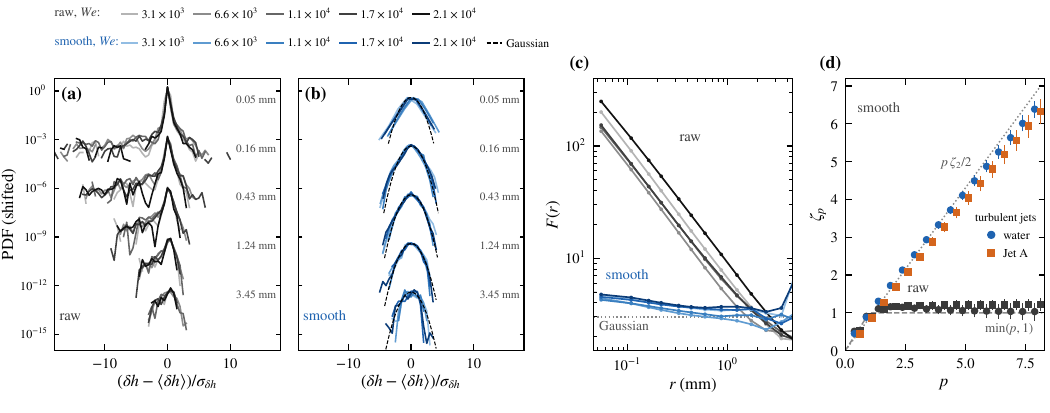}
\caption{\label{fig:inter}Increment statistics of the turbulent water jet in $6\le t\le9$~ms. (a,b) PDFs of $\delta_rh$ normalized by their mean and standard deviation for the raw interface (a) and its smooth part (b) at the five $We$ (light to dark: increasing $We$; FV), for five separations $r$ (shifted downward by $10^{3}$ per separation); dashed: Gaussian. (c) Flatness $F(r)$ for the five $We$ (mean of the views): raw (grey) and smooth (blue); dotted: 3. (d) Scaling exponents $\zeta_p$ of the raw interface (grey) and of its smooth part (colour) for the turbulent water and Jet A jets, fitted for $0.16\le r\le1.62$~mm (mean over $We$ and views; bars: spread). Dashed: $\min(p,1)$; dotted: $p\zeta_2/2$.}
\end{figure*}

\textit{Intermittency.} The spectra show that the smooth interface behaves as capillary waves and the increment statistics show that the jumps behave as shocks (Fig.~\ref{fig:inter}). Following common practice in wave turbulence \cite{falcon_experiments_2022,nazarenko_lukaschuk_2010}, we show the probability density functions (PDFs) of the elevation increments $\delta_rh=h(x+r)-h(x)$, normalized by their standard deviation $\sigma_{\delta h}$ and stacked by separation $r$ (Fig.~\ref{fig:inter}(a,b)). At the smallest separations, the raw PDFs of all five $We$ consist of a narrow core and tails that extend beyond $10\sigma_{\delta h}$, mostly on the negative side, i.e., the jumps are abrupt drops of $h$ in the downstream direction, and the interface is anisotropic. The raw flatness $F=\langle(\delta h-\langle\delta h\rangle)^4\rangle/\sigma_{\delta h}^4$ exceeds $10^{2}$ and decreases approximately as $r^{-1}$ (Fig.~\ref{fig:inter}(c)), as expected for isolated discontinuities \cite{frisch_turbulence_1995,bec_burgers_2007}. The structure functions $S_p(r)=\langle|\delta_rh|^p\rangle$ of order $p$ scale as $S_p\propto r^{\zeta_p}$, and the exponents $\zeta_p$ of the raw interface saturate near one (Fig.~\ref{fig:inter}(d)), as $\zeta_p=\min(p,1)$ in Burgers turbulence \cite{frisch_turbulence_1995,bec_burgers_2007}. The smooth part, in contrast, has nearly Gaussian PDFs, a flatness only slightly above 3 (4--5 at the smallest $r$), and exponents that grow almost linearly with $p$ ($\zeta_p\approx p\zeta_2/2$ \cite{frisch_turbulence_1995} with $\zeta_2\approx1.7$), identically for both liquids. Temporal increments at a fixed point show similar statistical behavior \cite{SM}.

\begin{figure}[t]
\includegraphics[width=\columnwidth]{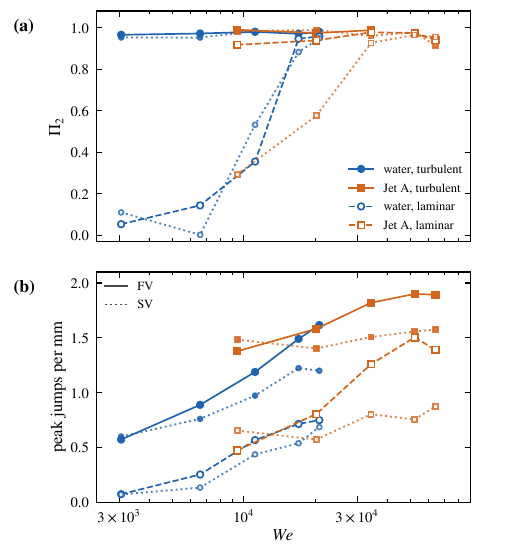}
\caption{\label{fig:we}Role of the Weber number. (a) Share $\Pi_2$ of $S_2$ carried by the increments that contain a jump, at $r=54~\mu$m in $6\le t\le9$~ms, and (b) peak number of jumps per mm (maximum in time of the run-averaged density after a 1-ms running mean), for the four jets (blue: water, orange: Jet A; filled: turbulent, open: laminar). FV: solid (turbulent) and dashed (laminar) lines; SV: dotted lines.}
\end{figure}

The share of a structure function carried by the jumps can help characterize relative contribution. An increment $\delta_rh$ spans the rows from $x$ to $x+r$; it is singular if a jump lies within this span and smooth otherwise. With $s$ the fraction of singular increments, and $S_p^{\rm smooth}$ and $S_p^{\rm jump}$ the averages of $|\delta_rh|^p$ over the smooth and the singular increments, $S_p=(1-s)S_p^{\rm smooth}+sS_p^{\rm jump}$. The share of $S_p$ carried by the jumps is then $\Pi_p=sS_p^{\rm jump}/S_p$. Such conditional averaging was used to show that shocks dominate the structure functions of Burgers turbulence \cite{frisch_turbulence_1995,bec_burgers_2007} and to attribute the intermittency of wave turbulence to steep crests \cite{falcon_origin_2010}. At the smallest separation ($r=54~\mu$m, one pixel), only 3--7\% of the increments of the turbulent jets contain a jump ($s=0.03$--0.07), yet these carry more than 90\% of $S_2$ ($\Pi_2>0.9$) for both liquids and at every $We$ (Fig.~\ref{fig:we}(a)).

\textit{Role of the Weber number.} If the jumps and the smooth interface are distinct components, the forcing may affect them differently (Fig.~\ref{fig:we}). The number of jumps grows with $We$ for every jet (Fig.~\ref{fig:we}(b)). The share of $S_2$ carried by the jumps responds instead as a switch (Fig.~\ref{fig:we}(a)). At the two lowest $We$, the laminar water jet develops almost no jumps, and the raw and smooth spectra nearly coincide \cite{SM}. Beyond $We\approx10^{4}$ jumps appear, and by $We\approx2$--$3\times10^{4}$ they carry about 90\% of $S_2$ for both laminar jets, although the surface tensions differ by a factor of three. A spatial jump density about half that of the corresponding turbulent cases thus can suffice for the jumps to dominate the statistics.

\textit{Time scales.} What sets the pace of the relaxation toward the KZ state? The time at which the smooth spectrum reaches $\bk=3.4$ is about 8--11~ms for the turbulent jets and 3--10~ms for the laminar ones, with no systematic dependence on $We$ (Fig.~S3(g) \cite{SM}). It is an order of magnitude longer than the inertial breakup time $t_i=(d/u_a)(\rho_l/\rho_a)^{1/2}=0.3$--1~ms and much shorter than the capillary time of the jet, $t_c=(\rho_ld^3/\sigma)^{1/2}=55$~ms (water) and 85~ms (Jet A) (both shown in Fig.~S3(g) \cite{SM}). It is comparable, instead, to the capillary periods $2\pi/\Omega(k)$ of the fitted wavelengths, 0.6--9~ms in water and 0.9--13~ms in Jet A. Consistently, Jet A relaxes later than water, by factors of 1.25 (turbulent jets) and 1.54 (laminar jets), compared with the ratio 1.55 of the capillary times. In a companion study, the fractal dimension $D$ of the same interfaces rises and decays on the capillary time $t_c$ and saturates at $D\approx1.3$, between the values expected for sparse jumps ($D\approx1$) and for a Gaussian interface with the same $k^{-2}$ spectrum ($D=1.5$) \cite{rao_fractal_2026}.

\textit{Discussion.} Why should a weak-turbulence prediction hold on an interface which is rough/steep even between the jumps (rms slope is 0.5 for the turbulent jets \cite{SM})? The KZ spectra are derived for small steepness, yet experiments and simulations of capillary wave turbulence recover them beyond this limit, for moderately steep waves \cite{pan_capillary_2014,deike_capillary_2014,falcon_experiments_2022}. Here, the strongest nonlinearity, i.e., overturning and pinch-off, is associated with the jumps. These act as coherent structures that break down wave turbulence at large steepness \cite{biven_breakdown_2001,newell_intermittency_2001}, carry the intermittency, and leave a nearly Gaussian interface between them, as weak wave turbulence assumes. Removing them reveals the underlying hidden wave spectrum.

Furthermore, the following interpretations warrant comment. (i) Slope discontinuities (kinks) yield $E(k)\propto k^{-4}$ \cite{kuznetsov_singularities_2004}, close to the late exponents. (ii) The interface is not continuously forced but relaxes freely after the blast. In decaying capillary wave turbulence, the spectrum retains its KZ shape while its level decays \cite{deike_decay_2012}. Here also, the compensated spectra $k^{15/4}E(k)$ are flat across the fit band after 12~ms (Fig.~S3(h) \cite{SM}). Viscous damping may also subsequently steepen the spectrum. (iii) Capillary wave turbulence does not exhibit an inverse cascade \cite{nazarenko_wave_2011}, and any transfer toward larger scales would arise from the merging of jumps, pinch-off and the selective damping of short waves. (iv) The elevation $h(x,t)$ is a one-dimensional cut of a two-dimensional interface. For strictly one-dimensional capillary waves, three- and four-wave resonances are absent, and five-wave interactions predict $E(k)\propto k^{-27/8}$ and $E(\omega)\propto\omega^{-31/12}$, consistent with experiments in a narrow channel \cite{ricard_falcon_2021}. On the jet, waves also travel around the interface \cite{marmottant_spray_2004, rao_secondary_2026, rao_selfsimilar_2025}, so that triads are probably allowed. The late exponents ($\bk\approx3.7$--3.9) are closer to the two-dimensional KZ value $15/4$ than to $27/8$.

The interface of a fragmenting liquid therefore has two faces. Its raw statistics follow $k^{-2}$ spectra, large flatness, and saturating exponents, and are insensitive to the forcing \cite{kuznetsov_singularities_2004,bec_burgers_2007}. Between the jumps, a capillary wave field relaxes toward the KZ state, independent of the liquids, the jet state, and the Weber number presently considered. This identifies a component of the atomization and interfacial deformation cascade described by wave turbulence. It provides an avenue for statistical models that describe the intermediate state of the disintegrating interface punctuated by singular events that eventually detach droplets. The same decomposition should apply to other strongly forced interfaces, such as breaking waves, sheared gas--liquid layers in other primary and secondary atomization scenarios, and impacting drops.

\begin{acknowledgments}
S. J. R. and A. A. acknowledge the Prime Minister's Research Fellowship (PMRF). S. B. acknowledges support from the J.C. Bose Grant by Anusandhan National Research Foundation (ANRF) and Indian National Academy of Engineering (INAE) Chair professorship.
\end{acknowledgments}

\bibliography{references}

\clearpage
\onecolumngrid
\setcounter{figure}{0}\renewcommand{\thefigure}{S\arabic{figure}}
\setcounter{table}{0}\renewcommand{\thetable}{S\arabic{table}}
\setcounter{equation}{0}\renewcommand{\theequation}{S\arabic{equation}}
\setcounter{section}{0}\setcounter{secnumdepth}{1}\renewcommand{\thesection}{S\arabic{section}}
\begin{center}
{\large\bfseries Supplemental Material for ``Hidden wave turbulence of a fragmenting fluid interface''}\\[6pt]
Saini Jatin Rao, Akhil Aravind, Akarsh Choudhary and Saptarshi Basu\\[2pt]
{\itshape Department of Mechanical Engineering, Indian Institute of Science, Bengaluru 560012, India}
\end{center}
\vspace{6pt}

This Supplemental Material follows the Letter: the experiments (Sec.~\ref{sm:exp}); the interface, its jumps and its smooth part (Sec.~\ref{sm:interface}); the relaxation of the smooth spectrum (Sec.~\ref{sm:time}); the frequency spectra and the removal of the Doppler shift (Sec.~\ref{sm:doppler}); the increment statistics in space and time (Sec.~\ref{sm:inter}); and the limitations (Sec.~\ref{sm:limits}). The figures show all conditions: both liquids, both jet states (laminar or turbulent), both views, all Weber numbers, and the four 3-ms temporal windows. In some places, as stated, a value for a jet state is the mean over the five Weber numbers and the two views, and bars give the spread (standard deviation) over them.

\section{Experiments}\label{sm:exp}

\begin{figure}[!htbp]
\includegraphics[width=\linewidth,height=0.85\textheight,keepaspectratio]{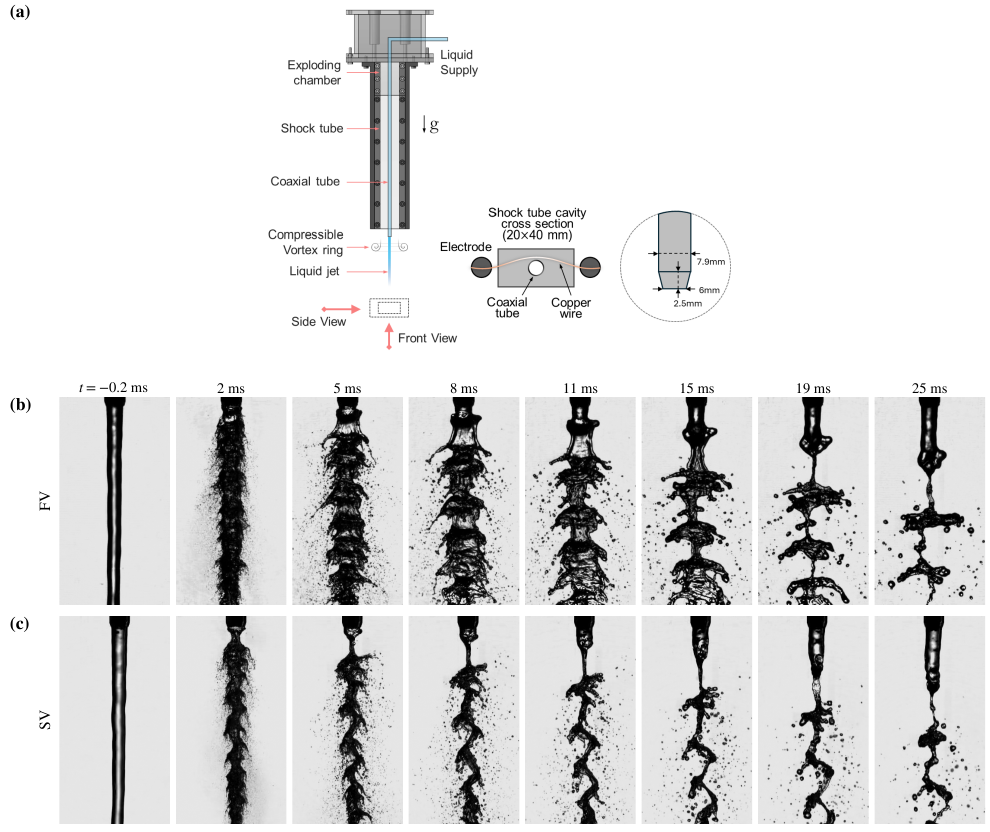}
\caption{\label{fig:S1}(a) Set-up: shock tube with the exploding wire (cross section in the middle) and the coaxial liquid supply; the inset shows the nozzle. The rectangles below the tube mark the imaged region, viewed from the front and the side. (b,c) Wide-field images of the turbulent water jet at $We=1.7\times10^{4}$ in front view (b) and side view (c), from before the interaction ($t=-0.2$~ms) to $t=25$~ms; the airflow is directed downward along the jet.}
\end{figure}

A thin copper wire at the closed end of a shock tube of rectangular cross section ($20\times40$~mm$^2$, length 325~mm) is exploded by a pulsed power supply charged to 6--10~kV (Fig.~\ref{fig:S1}(a)). The resulting blast wave leaves the open end with a Mach number $M_s=1.28$--1.68 and is followed by an airflow that decays within $\approx0.3$--0.45~ms \cite{rao_blast_2025}. The liquid is supplied through a tube mounted coaxially inside the shock tube and issues downward as a jet of diameter $d=6$~mm (inset of Fig.~\ref{fig:S1}(a)). At the larger flow rate, the jet surface is wrinkled before the interaction (turbulent jet); at the smaller one, it is smooth (laminar jet). The velocity $u_a$ and density $\rho_a$ of the air behind the shock follow from the normal-shock relations for air, and define the Weber number $We=\rho_a u_a^2d/\sigma$ and the inertial breakup time $t_i=(d/u_a)(\rho_l/\rho_a)^{1/2}$ \cite{ranger_nicholls_1969,theofanous_aerobreakup_2011}. The capillary time of the jet is $t_c=(\rho_ld^3/\sigma)^{1/2}$. All conditions are listed in Table~\ref{tab:cond}.

The jet is imaged by back-lit shadowgraphy simultaneously in front view (FV) and side view (SV), with two high-speed cameras (Photron SA5) fitted with macro lenses (Tokina AT-X PRO M100 F2.8 D), each facing a white light source with diffuser plates. The analysis uses a field of view of $256\times312$~px ($13.8\times16.8$~mm$^2$, 54~$\mu$m per pixel) on one side of the jet, recorded at 75~kfps. Four to six runs are recorded for each condition.

Figure~\ref{fig:S1}(b,c) shows the whole jet in a wider field of view, recorded at 50~kfps, for the turbulent water jet at $We=1.7\times10^{4}$. Within 2~ms, the jet is stripped along its entire length. In the front view, corrugation coarsens and then spreads, eventually forming a fishbone-like pattern. In the side view, the same structures appear relatively flatter with lower transverse spread. This is attributed to asymmetric airflow emanating from the rectangular shock tube opening, resulting in a pinching-like action at the jet interface. These wide-field images, captured at 160~$\mu$m per pixel, are not used in the analysis; they were recorded in separate runs, not simultaneously with the field of view used for the analysis.

\begin{table}[h]
\caption{\label{tab:cond}Experimental conditions. Top: Mach number of the blast wave, air velocity and density behind it, and the resulting Weber number and inertial breakup time for each liquid. Bottom: liquids and jets ($Re=\rho_lU_jd/\mu_l$, $Oh=\mu_l/(\rho_l\sigma d)^{1/2}$).}
\begin{ruledtabular}
\begin{tabular}{cccccccc}
Charging voltage (kV) & $M_s$ & $u_a$ (m\,s$^{-1}$) & $\rho_a$ (kg\,m$^{-3}$) & $We$, water & $We$, Jet A & $t_i$, water (ms) & $t_i$, Jet A (ms) \\
\hline
6 & 1.28 & 144 & 1.76 & $3.1\times10^{3}$ & $9.4\times10^{3}$ & 0.99 & 0.88 \\
7 & 1.40 & 198 & 2.00 & $6.6\times10^{3}$ & $2.0\times10^{4}$ & 0.68 & 0.60 \\
8 & 1.51 & 245 & 2.23 & $1.1\times10^{4}$ & $3.4\times10^{4}$ & 0.52 & 0.46 \\
9 & 1.62 & 289 & 2.44 & $1.7\times10^{4}$ & $5.2\times10^{4}$ & 0.42 & 0.37 \\
10 & 1.68 & 312 & 2.56 & $2.1\times10^{4}$ & $6.4\times10^{4}$ & 0.38 & 0.34 \\
\end{tabular}
\vspace{6pt}
\begin{tabular}{lcccc}
 & \multicolumn{2}{c}{water} & \multicolumn{2}{c}{Jet A} \\
\hline
$\rho_l$ (kg\,m$^{-3}$), $\sigma$ (mN\,m$^{-1}$), $\mu_l$ (mPa\,s) & \multicolumn{2}{c}{998, 72, 1.0} & \multicolumn{2}{c}{782, 23.4, 1.22} \\
$Oh$, $t_c$ (ms) & \multicolumn{2}{c}{$1.5\times10^{-3}$, 55} & \multicolumn{2}{c}{$3.7\times10^{-3}$, 85} \\
jet & turbulent & laminar & turbulent & laminar \\
flow rate (L\,min$^{-1}$) & 1.70 & 0.50 & 1.77 & 0.57 \\
$U_j$ (m\,s$^{-1}$) & 1.00 & 0.29 & 1.04 & 0.34 \\
$Re$ & $6.0\times10^{3}$ & $1.8\times10^{3}$ & $4.0\times10^{3}$ & $1.3\times10^{3}$ \\
\end{tabular}
\end{ruledtabular}
\end{table}

\section{Interface elevation, jumps and smooth part}\label{sm:interface}

\textit{Interface elevation.} In each frame the liquid is segmented by an intensity threshold with sub-pixel interpolation of the edge, detached droplets and fragments are excluded, and the outermost edge of the liquid connected to the jet is located along each row $x$. Its distance from the edge of the undisturbed jet is the elevation $h(x,t)$, which is single-valued by construction, and where a lobe or ligament overhangs, $h$ switches between neighboring rows from one structure to the other. Frames recorded before the interaction provide the edge-detection noise.

\textit{Why the outermost edge.} A shadowgraph is a projection where only the outer boundary of the liquid is detected unambiguously, whereas inner edges are hidden. Spectra, increments, and structure functions moreover require a single-valued elevation, as measured by probes or profilometry in wave-turbulence experiments \cite{falcon_experiments_2022,berhanu_space_2013}. The outermost edge provides both. Its jumps are therefore projected singularities: the interface itself is continuous but multivalued where an interface folds over, or a ligament overhangs, and the single-valued edge switches there from one structure to another. They originate, however, from the steepening, overturning and pinch-off of the interface, which are singular events associated with interfacial dynamics \cite{eggers_physics_2008,kuznetsov_singularities_2004}. In projection, the jumps mark where the interface has developed such a singularity.

\textit{Jumps.} A jump is a height difference larger than $\theta=3$~px (0.16~mm) between neighbouring rows. The threshold is fixed in pixels for all liquids, jets and Weber numbers. Thresholds of 2 and 5~px change the smooth exponent $\bk$ by at most 0.3 and leave its evolution unchanged; a larger threshold leaves more fronts in the smooth part and lowers $\bk$.

\textit{Smooth part.} For spectra, each jump increment is replaced by the slope interpolated from the neighbouring increments. Increments $\delta_rh=h(x+r)-h(x)$ are computed for separations from 1 to 128~px, on the whole record (raw), within each smooth segment separately (smooth), or for the stencils that contain a jump (singular). Every raw increment is thus either smooth or singular. Temporal increments $\delta_\tau h=h(x,t+\tau)-h(x,t)$ are taken at a fixed row $x$ in the same way, with jumps defined as changes larger than $\theta$ between consecutive frames. A second-order increment can also be estimated \cite{falcon_roux_audit_2010}, but since the present study focuses more on elevation jumps than on slope discontinuities, a first-order increment is considered.

\textit{Fit band.} Spectral exponents are fitted for wavelengths of 10--60~px (0.54--3.24~mm). The lower limit ensures that every fitted wave is resolved by at least ten pixels, so that its amplitude and slope are not degraded by edge detection and the jump criterion; the upper limit ensures that at least a few wavelengths are within the field of view. In this band, the median ratio of the smooth spectrum to the noise spectrum in $6\le t\le9$~ms is $\gtrsim 20$ for the turbulent jets, about 7 for the laminar water jet, and $\gtrsim10^2$ for the laminar Jet A jet; it decreases in later windows, to 4--6 in $12\le t\le15$~ms for the water jets and the turbulent Jet A jet. The band lies in the capillary range, $k\gg(\rho_lg/\sigma)^{1/2}\approx0.4$--0.6~rad\,mm$^{-1}$.

\begin{figure}[!htbp]
\includegraphics[width=\linewidth,height=0.85\textheight,keepaspectratio]{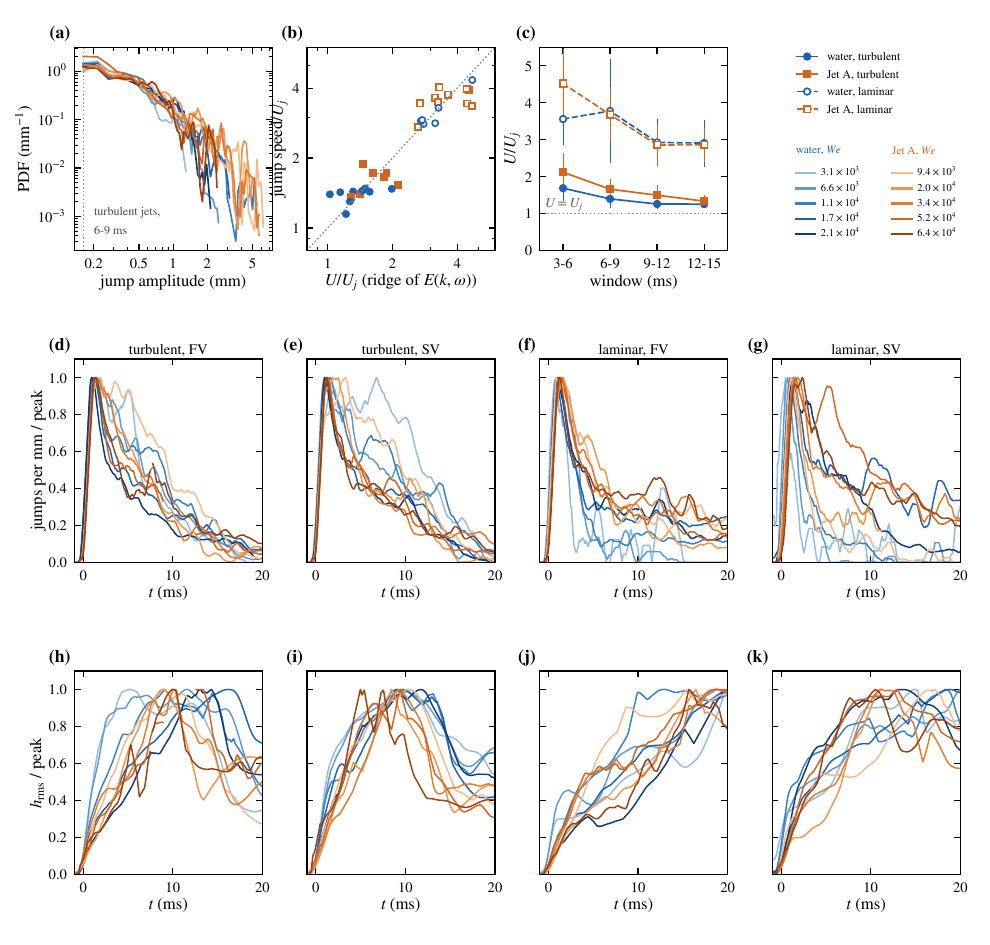}
\caption{\label{fig:S2}Jumps. (a) PDF of jump amplitudes of the turbulent jets at the five $We$ in $6\le t\le9$~ms (both views); dotted: threshold. (b) Speed of tracked jumps versus the speed $U$ of the ridge of $E(k,\omega)$, both normalized by the jet velocity, for every condition in $6\le t\le9$~ms; dotted: equality. (c) $U/U_j$ in each window. (d--g) Number of jumps per mm and (h--k) rms elevation versus time, each normalized by its peak, for every $We$ (1-ms running mean): turbulent jets in FV (d,h) and SV (e,i), laminar jets in FV (f,j) and SV (g,k).}
\end{figure}

\textit{Jump statistics.} (Fig.~\ref{fig:S2}). Jump amplitudes range from the threshold to a few millimeters for the turbulent jets of both liquids (Fig.~\ref{fig:S2}(a)). Jumps tracked from frame to frame move at the speed that matches the $U$ of the ridge of the spatiotemporal spectra $E(k,\omega)$ (Fig.~\ref{fig:S2}(b); Sec.~\ref{sm:doppler}). The prominent surface features themselves move at $U\approx1.2$--$2.1\,U_j$ for the turbulent and 2.9--4.5$\,U_j$ for the laminar jets and slows down toward $U_j$ (Fig.~\ref{fig:S2}(c)). It is likely driven by shear in the airflow rather than merely carried by the bulk jet velocity. The number of jumps per mm peaks about 1~ms after the onset of the interaction and then decays, while the rms elevation grows to 1--3~mm over 5--12~ms for turbulent jets (Fig.~\ref{fig:S2}(d--k)). The interface coarsens into fewer but larger structures, reminiscent of the merging of shocks in decaying Burgers turbulence \cite{bec_burgers_2007}. Normalized by their peaks, the curves of the five $We$ and the two liquids nearly collapse in physical time; the peak values, which grow with $We$, are compared in Fig.~5(a) of the Letter. For the laminar jets, the normalized jump densities of the two liquids collapse better against $t/t_c$ than against $t$, whereas for the turbulent jets physical time collapses better.

\section{Relaxation of the smooth spectrum}\label{sm:time}

\begin{figure}[!htbp]
\includegraphics[width=\linewidth,height=0.85\textheight,keepaspectratio]{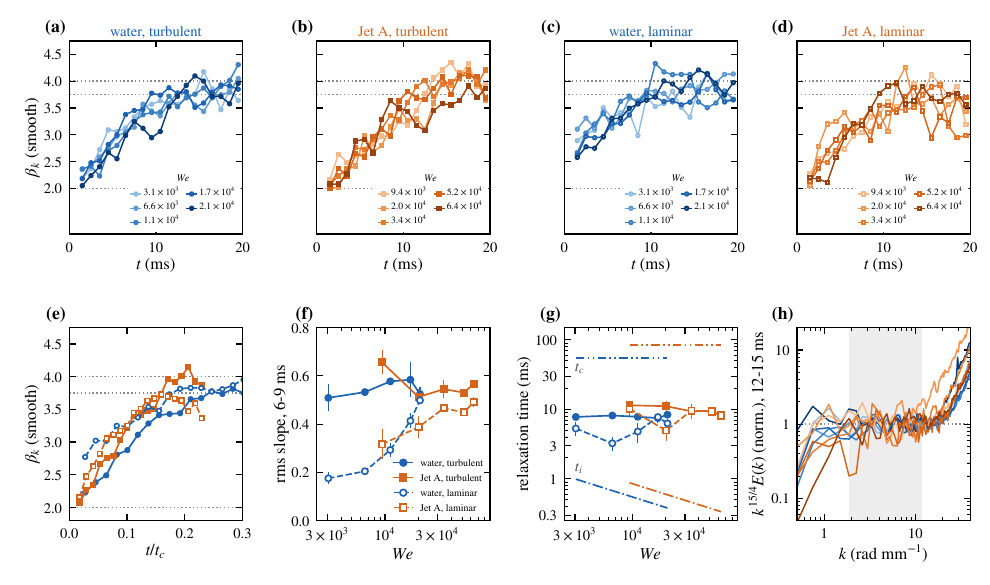}
\caption{\label{fig:S3}Relaxation of the smooth spectrum. (a--d) $\bk$ of the smooth part in 1-ms bins for each $We$ (mean of the views) and each jet. (e) $\bk$ of the smooth part versus $t/t_c$ (mean over $We$ and views). (f) rms slope of the smooth part in $6\le t\le9$~ms and (g) time at which $\bk$ first reaches 3.4, versus $We$ (bars: FV--SV spread); dash-dotted in (g): inertial breakup time $t_i$ (bottom) and capillary time $t_c$ (top) of water and Jet A. (h) Compensated smooth spectra $k^{15/4}E(k)$ of the turbulent jets in $12\le t\le15$~ms for every $We$ (mean of the views), normalized by their mean for $3<k<6$~rad\,mm$^{-1}$; shaded: fit band. Dotted lines: 2, $15/4$ and 4 in (a--e); 1 in (h).}
\end{figure}

\textit{Spatial spectra} (Fig.~\ref{fig:S3}). For each frame, $h(x)$ is detrended, tapered by a Hann window (rescaled to conserve variance) and Fourier transformed. Spectra are averaged over the frames of a 1-ms bin or a 3-ms window and over the runs, then averaged in equal intervals of $\log k$ and fitted by $k^{-\bk}$ in the fit band. The exponent of the smooth part rises from 2--2.8 to 3.7--3.9 within 15~ms at every $We$, for all four jets (Fig.~\ref{fig:S3}(a--d)). The scatter between Weber numbers is comparable to that between runs. Against $t/t_c$, the laminar jets of the two liquids collapse, whereas the turbulent jets collapse slightly better in physical time (Fig.~\ref{fig:S3}(e) and Fig.~3(b) of the Letter). In $6\le t\le9$~ms, the rms slope of the smooth part, $\epsilon=(\pi^{-1}\sum_kk^2E\,\Delta k)^{1/2}$ \cite{nazarenko_wave_2011,falcon_experiments_2022}, is 0.5--0.65 for the turbulent jets and grows with $We$ from 0.2 to 0.5 for the laminar ones (Fig.~\ref{fig:S3}(f)). In $12\le t\le15$~ms, the compensated spectra $k^{15/4}E(k)$ \cite{pan_capillary_2014,deike_capillary_2014} of the turbulent jets are flat across the fit band for every $We$ and both liquids (Fig.~\ref{fig:S3}(h)), i.e., the KZ range can be seen directly. Beyond about 15~rad\,mm$^{-1}$, they rise as the spectrum approaches the noise level.

\textit{Time scales.} The relaxation time, at which $\bk$ first reaches 3.4, is 3--11~ms (Fig.~\ref{fig:S3}(g)). It is an order of magnitude longer than the inertial breakup time and the duration of the airflow, and much shorter than the capillary time of the jet. It is comparable to the capillary periods $2\pi/\Omega(k)$ of the fitted wavelengths, 0.6--8.7~ms in water and 0.9--13~ms in Jet A. Two further time scales can be considered. The nonlinear transfer time of weak capillary turbulence, $\tau_{\rm nl}\sim(\epsilon^2\Omega)^{-1}$ \cite{nazarenko_wave_2011,newell_wave_2011}, ranges in water from 0.4~ms at the shortest to 5.5~ms at the longest fitted wavelength for $\epsilon\approx0.5$. At the long-wave end, it is again comparable to the relaxation time. Viscous damping, $\tau_\nu=(2\nu k^2)^{-1}$ with $\nu$ the kinematic viscosity \cite{lamb_1932,deike_decay_2012}, ranges from 2.4--3.7~ms (Jet A - water) at the shortest fitted wavelength to 85--130~ms at the longest. It is expected to affect the short waves at late times and may account for exponents above $15/4$.

\section{Frequency spectra and the Doppler shift}\label{sm:doppler}

\textit{Why the Doppler shift must be removed.} A wave of wavenumber $k$ and intrinsic frequency $\Omega$ on a surface moving at speed $U$ is observed at a fixed point at the frequency as $\omega=\Omega+Uk$, which is the Doppler shift of waves on a current \cite{peregrine_1976}. For capillary waves, $\Omega(k)=(\sigma k^3/\rho_l)^{1/2}$, and in the fit band $Uk$ exceeds $\Omega(k)$ for $U\gtrsim1$~m\,s$^{-1}$. A fixed probe then records mainly the advection of the pattern. For a frozen pattern, $h=f(x-Ut)$, one obtains $\bw=\bk$ \cite{taylor_spectrum_1938}, irrespective of the dynamics. Since the shift depends on $k$, it cannot be removed from a point measurement by a single frequency shift and requires the space--time spectrum $E(k,\omega)$, which is the standard tool to identify the dispersion relation in wave turbulence \cite{herbert_2010,berhanu_space_2013}.

\begin{figure}[!htbp]
\includegraphics[width=\linewidth,height=0.85\textheight,keepaspectratio]{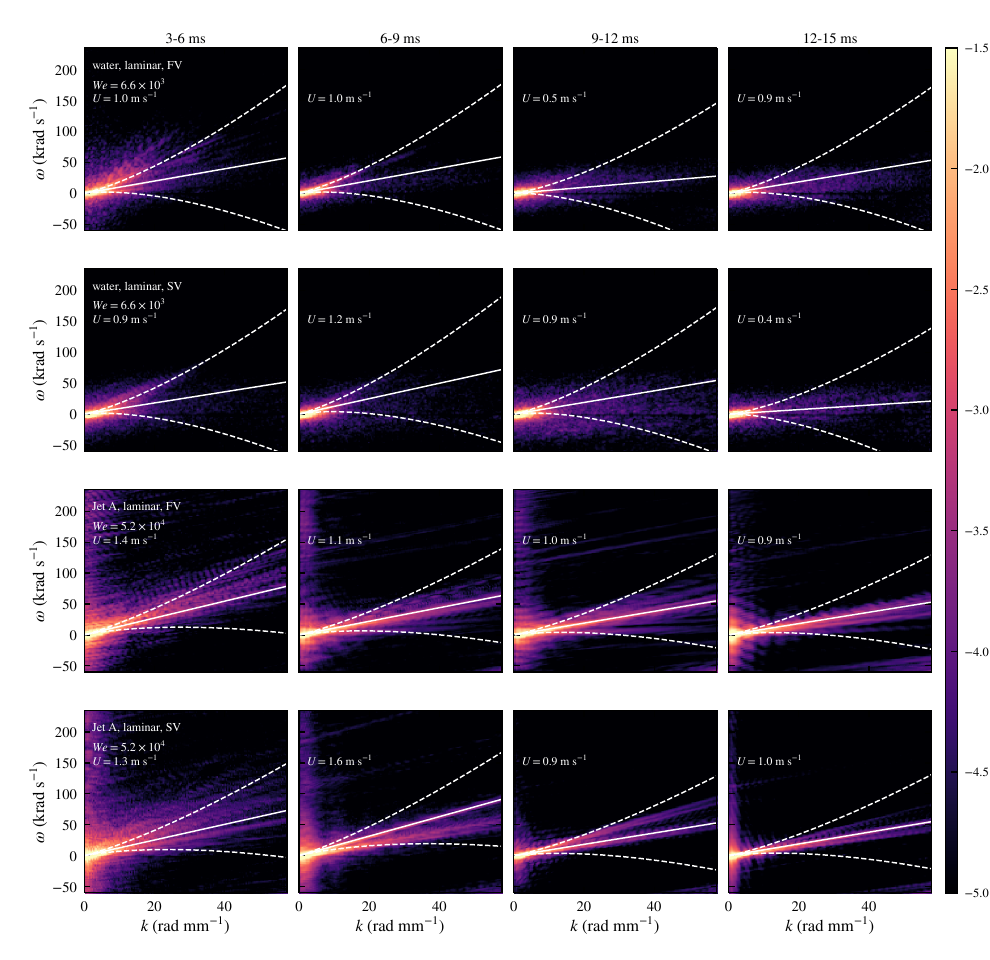}
\caption{\label{fig:S4}$E(k,\omega)$ of the laminar jets in the four windows (columns): water at $We=6.6\times10^{3}$ (FV and SV, rows 1--2) and Jet A at $We=5.2\times10^{4}$ (FV and SV, rows 3--4). Solid: $\omega=Uk$, with the carrier speed $U$ of each window; dashed: $\omega=Uk\pm\Omega(k)$ with the liquid's own $\sigma/\rho_l$; colour: $\log_{10}E$.}
\end{figure}

\begin{figure}[!htbp]
\includegraphics[width=\linewidth,height=0.85\textheight,keepaspectratio]{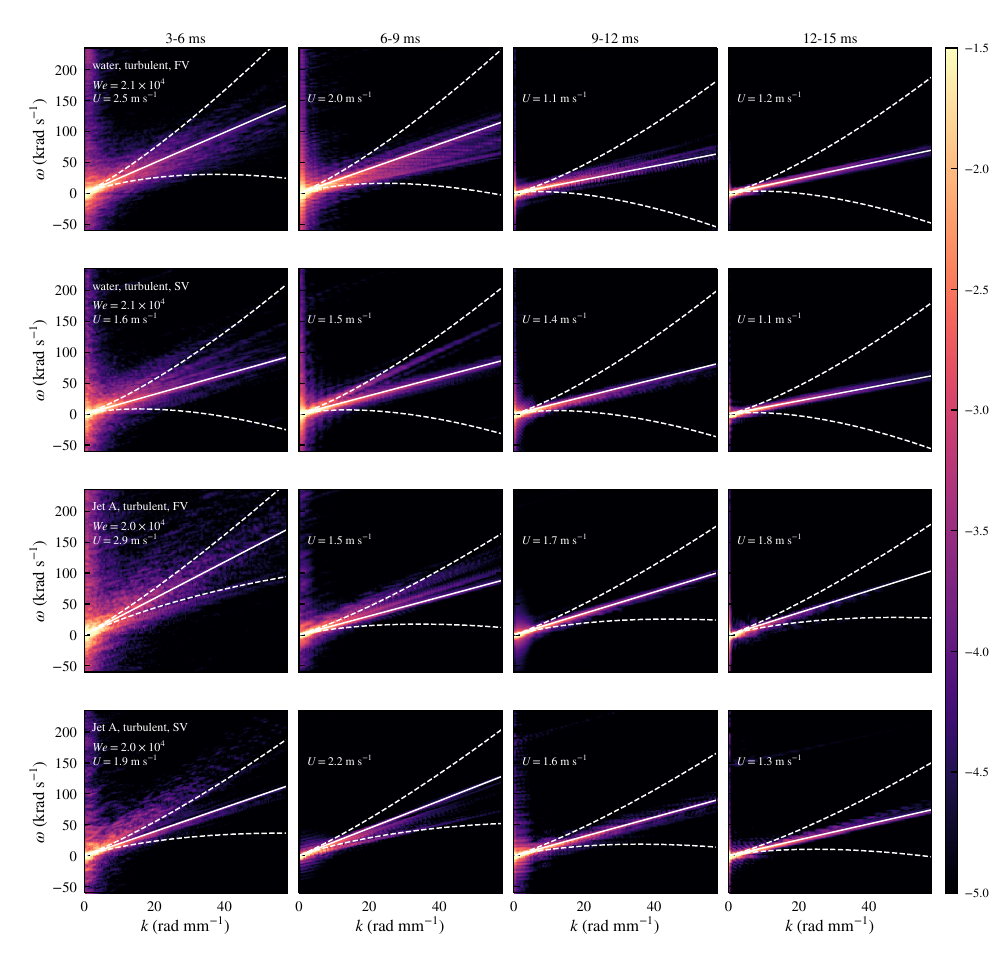}
\caption{\label{fig:S5}As Fig.~\ref{fig:S4}, for the turbulent jets: water at $We=2.1\times10^{4}$ (rows 1--2) and Jet A at $We=2.0\times10^{4}$ (rows 3--4).}
\end{figure}

\textit{Space--time spectra} (Figs.~\ref{fig:S4} and \ref{fig:S5}). Blocks of $h(x,t)$ lasting 3.4~ms (256 frames), shifted by 0.85~ms, are detrended, tapered by a two-dimensional Hann window, and Fourier transformed in $x$ and $t$. For each block, the carrier speed $U$ is the speed ($-2$ to 6~m\,s$^{-1}$) that maximizes the energy on the line $\omega=Uk$ and on the branches $\omega=Uk\pm\Omega(k)$, as done for currents measured from the Doppler-shifted dispersion relation of surface waves \cite{young_radar_1985,smeltzer_2019}. Most of the energy lies near the advection line, around which the capillary branches open. The energy along this advection line belongs to structures carried without change of shape, i.e., frozen, including the jumps, whose tracked speed agrees with $U$ (Fig.~\ref{fig:S2}(b)). The upper capillary branch is visible as a separate diffused ridge in the laminar water jet at low $We$, where jumps are nearly absent (Fig.~\ref{fig:S4}, rows 1--2), and as a shoulder above the line in the laminar Jet A jet and in the turbulent jets in $3\le t\le9$~ms (Fig.~\ref{fig:S4}, rows 3--4, and Fig.~\ref{fig:S5}). At later times, the energy concentrates on the line, and $U$ decreases toward $U_j$.

\begin{figure}[!htbp]
\includegraphics[width=\linewidth,height=0.85\textheight,keepaspectratio]{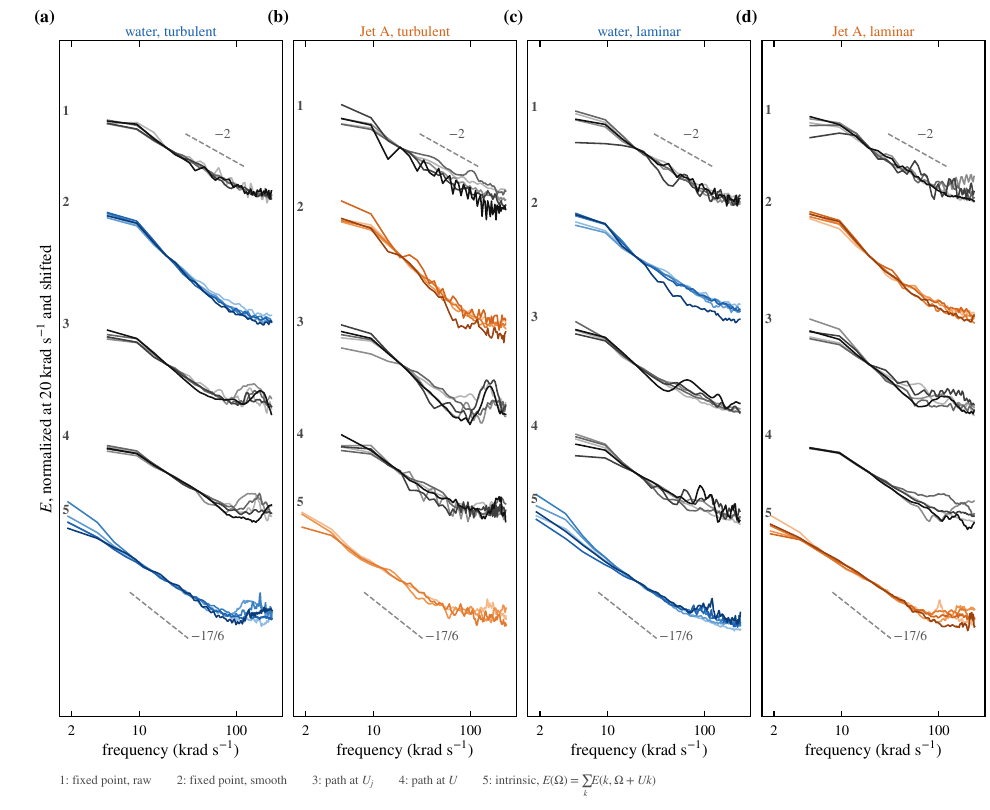}
\caption{\label{fig:S6}Frequency spectra in $6\le t\le9$~ms (FV) for the four jets and five $We$ (light to dark: increasing $We$), normalized at 20~krad\,s$^{-1}$ and shifted vertically. From top to bottom: (1) fixed point, raw interface (grey); (2) fixed point, smooth part (colour); (3) path at $U_j$ and (4) path at $U$ (grey); (5) intrinsic spectrum $E(\Omega)=\sum_kE(k,\Omega+Uk)$ (colour). Dashed: $\omega^{-2}$ and $\Omega^{-17/6}$.}
\end{figure}

\begin{figure}[!htbp]
\includegraphics[width=\linewidth,height=0.85\textheight,keepaspectratio]{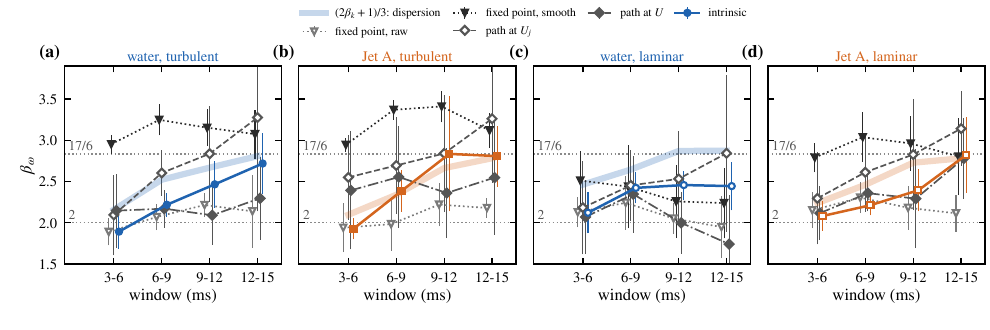}
\caption{\label{fig:S7}Frequency exponents of the five estimators in each window for the four jets (mean over $We$ and views; bars: spread). The intrinsic exponent is shown in the liquid's colour; thick light line: dispersion relation $(2\bk+1)/3$ with $\bk$ of the smooth part; dotted: 2 and $17/6$.}
\end{figure}

\textit{Estimators of the frequency spectrum} (Figs.~\ref{fig:S6} and \ref{fig:S7}). In Fig.~\ref{fig:S6} temporal spectra deduced using various methods (1-5) are illustrated. (1,2) Fixed point: $h(t)$ at fixed $x$, for the raw interface and the smooth part. (3) Path at the jet velocity: $h$ sampled along $x=x_0+U_jt$. (4) Path at the carrier speed: $h$ sampled along $x=x_0+Ut$ with $U(t)$ measured as above; along such a path the Doppler shift is removed, but a path leaves the field of view within about 10~ms. (5) Intrinsic spectrum: each wavenumber row of $E(k,\omega)$ is shifted by $Uk$, giving $E(k,\Omega)$ with $\Omega=\omega-Uk$, and the rows are summed, $E(\Omega)=\sum_kE(k,\Omega+Uk)$. Since $E(k,\omega)$ is that of the raw elevation, structures carried at $U$ without change of shape, the jumps included, fall at $\Omega\approx0$, below the fit band. This process excludes the jumps that contribute the highest energy. Although other jumps that form, merge, or move at different velocities persist in $E(\Omega)$, their effect is negligible when averaged over $k$. This estimator, used in the Letter, removes the Doppler shift at every $k$ and keeps all the energy. It is the frequency spectrum in the frame moving with the surface. The same transformation of measured space--time spectra into the frame of the moving medium is standard in plasma turbulence \cite{narita_2010,wilczek_narita_2012}, and the subtraction of $Uk$ to recover the intrinsic dispersion relation is standard for waves on currents \cite{peregrine_1976,martinblanco_kinematics_2026}. Fixed-point exponents are fitted in the band 14--81~krad\,s$^{-1}$, path exponents in 14--42~krad\,s$^{-1}$, and the intrinsic exponents in the band from 5.5--42~krad\,s$^{-1}$ (water; the upper limit, the intrinsic frequency of the shortest wavelength resolved by the edge, 4~px, is 27~krad\,s$^{-1}$ for Jet A). For free capillary waves, $E(\omega)d\omega=E(k)dk$ with dispersion law $\Omega\propto k^{3/2}$ maps both spectra $k^{-\bk}$ and $\omega^{-\bw}$ to the relation for exponents $\bw=(2\bk+1)/3$. The KZ exponent values $\bk=15/4$ and $\bw=17/6$ obey this relation \cite{zakharov_kolmogorov_1992,nazarenko_wave_2011}.

Figure~\ref{fig:S6} shows the five estimators for the four jets and all $We$ in $6\le t\le9$~ms. For each jet, the spectra of the five $We$ collapse once normalized by their value at 20~krad\,s$^{-1}$. The fixed-point spectrum of the raw interface (1) follows $\omega^{-2}$, probably originating from the frozen advection image and $k^{-2}$; that of the smooth part (2) is steeper, close to $\omega^{-\bk}$ (frozen pattern; $\bk=3.0$--3.5 in this window, Fig.~3(b) of the Letter), except for the laminar water jet, whose fixed-point spectrum is shallower; the intrinsic spectrum (5) is shallower, close to $\Omega^{-17/6}$, as the capillary dispersion relation requires. Along a path at $U$ (4) the Doppler shift is also removed, and its fitted exponent is lower (2.1--2.5), for two reasons: it is fitted at higher frequencies (from 14 instead of 5.5~krad\,s$^{-1}$), and the structures met along a single path move at speeds spread around $U$, so that part of the advection remains. The path at $U_j$ (3) still contains the advection at $U-U_j$ and is shown for completeness only. Figure~\ref{fig:S7} compares the exponents in all windows: the intrinsic exponent approximately follows the dispersion relation $(2\bk+1)/3$, whereas the fixed-point exponents deviate more.

\section{Increment statistics}\label{sm:inter}

\textit{Definitions.} The flatness $F=\langle(\delta h-\langle\delta h\rangle)^4\rangle/\sigma_{\delta h}^4$ is computed from the increments of each run and then averaged over runs. Structure functions $S_p=\langle|\delta h|^p\rangle$ are computed for $p=0.5$--8, and $\zeta_p$ is the least-squares slope of $\log S_p$ against $\log r$ for $r=3$--30~px (0.16--1.62~mm), or against $\log\tau$ for $\tau=3$--40 frames (0.04--0.53~ms). The PDFs are computed for each condition and view and standardized by their own mean and standard deviation. Bins are $\max(0.5\sigma_{\delta h}, 1~{\rm px})$ wide, and bins with fewer than five increments are omitted.

\textit{Isolated jumps.} Let $h$ contain steps of amplitude $\Delta$ at random positions with density $n_J$, superposed on a smooth part. The Fourier transform of a step is $\propto\Delta/(ik)$, so that $E(k)\propto n_J\langle\Delta^2\rangle k^{-2}$ \cite{kuznetsov_singularities_2004}. For $r\ll n_J^{-1}$, an increment contains at most one step, with probability $n_Jr$, so that $S_p(r)\simeq n_Jr\langle|\Delta|^p\rangle+S_p^{\rm smooth}(r)$. The jump term dominates above a crossover order, giving the bifractal law $\zeta_p=\min(p,1)$ of Burgers shocks \cite{frisch_turbulence_1995,bec_burgers_2007} and $F\simeq\langle\Delta^4\rangle/(\langle\Delta^2\rangle^2n_Jr)\propto r^{-1}$. A smooth field has $\zeta_2=\min(\bk-1,2)$ \cite{frisch_turbulence_1995,falcon_roux_audit_2010}, and a self-similar field $\zeta_p=p\zeta_2/2$ \cite{frisch_turbulence_1995}.

\textit{Share carried by the jumps.} An increment $\delta_rh=h(x+r)-h(x)$ involves the $r/\Delta x$ neighbouring-row differences between $x$ and $x+r$ (its stencil). It is singular if at least one of these differences is a jump ($>\theta$), and smooth otherwise; the smooth increments are exactly those computed within single smooth segments. At each separation, the sums of $|\delta_rh|^p$ and the numbers of increments are accumulated separately over the singular and the smooth increments of all frames and runs of a window. With $N$ the number of all increments and $N_J$ that of the singular ones, $s=N_J/N$ is the fraction of singular increments, $S_p^{\rm jump}=N_J^{-1}\sum_{\rm sing}|\delta_rh|^p$ and $S_p^{\rm smooth}=(N-N_J)^{-1}\sum_{\rm smooth}|\delta_rh|^p$ are the averages over each set, and $S_p=(1-s)S_p^{\rm smooth}+sS_p^{\rm jump}$ exactly. $S_p^{\rm jump}$ is thus the mean over all increments that contain a jump (one or more), not the moment of a single jump. The share of $S_p$ carried by the jumps is $\Pi_p=sS_p^{\rm jump}/S_p=\sum_{\rm sing}|\delta_rh|^p/\sum_{\rm all}|\delta_rh|^p$, the fraction of the total that the singular increments contribute. We use only $p=2$, directly related to the spectrum, and the smallest separation (one pixel). There, the stencil is a single pair of neighboring rows, $s$ is the fraction of neighboring-row differences that are jumps. At larger $r$ nearly every increment contains a jump, and the share tends to one trivially.

\begin{figure}[!htbp]
\includegraphics[width=\linewidth,height=0.9\textheight,keepaspectratio]{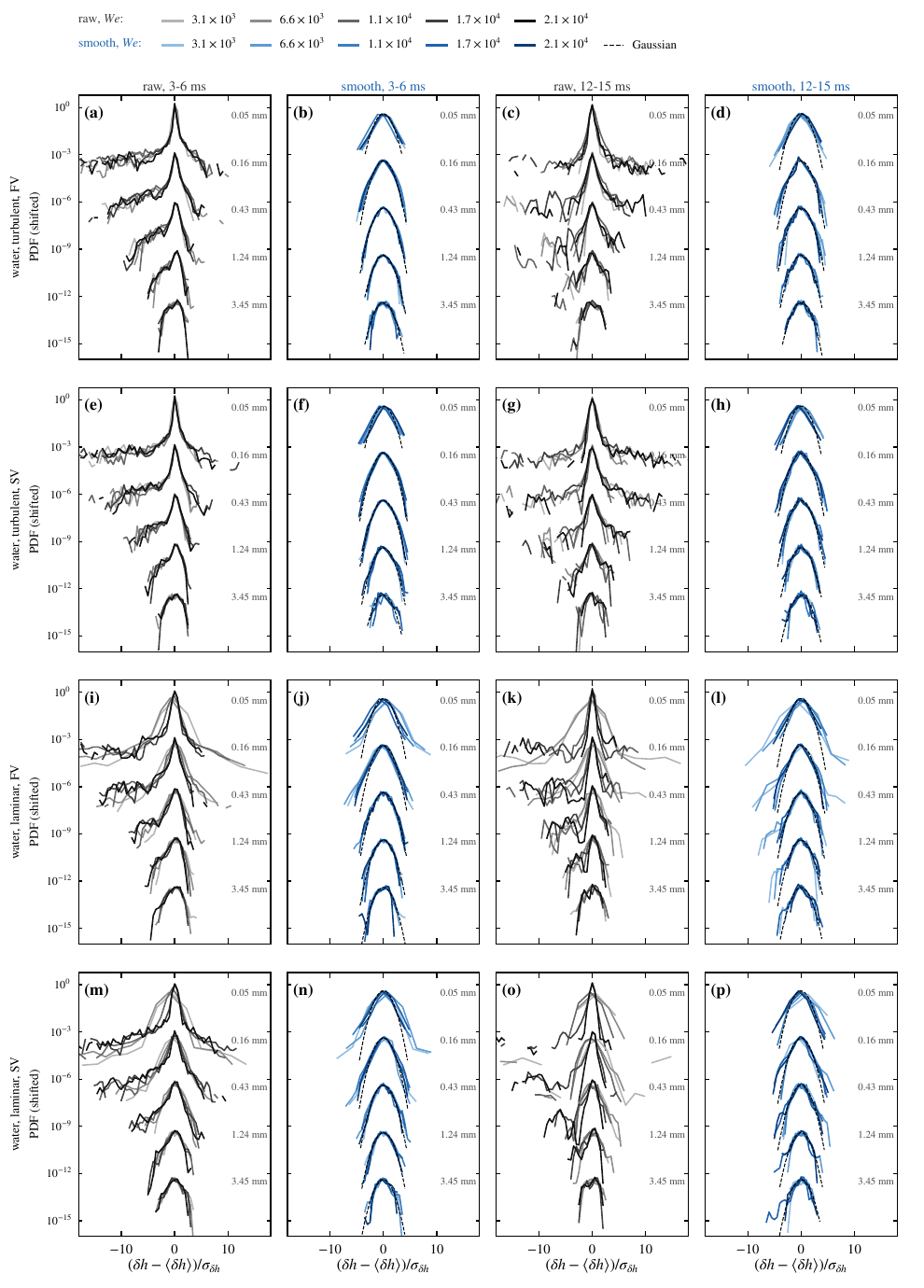}
\caption{\label{fig:S8}PDFs of the spatial increments $\delta_rh$ of the water jets, normalized by their mean and standard deviation, for the five $We$ (light to dark: increasing $We$), in the first ($3\le t\le6$~ms) and last ($12\le t\le15$~ms) windows, for the raw interface (grey) and its smooth part (blue; dashed: Gaussian). Consecutive separations $r$ (indicated) are shifted downward by $10^{3}$. Rows: turbulent jet FV and SV, laminar jet FV and SV.}
\end{figure}

\begin{figure}[!htbp]
\includegraphics[width=\linewidth,height=0.9\textheight,keepaspectratio]{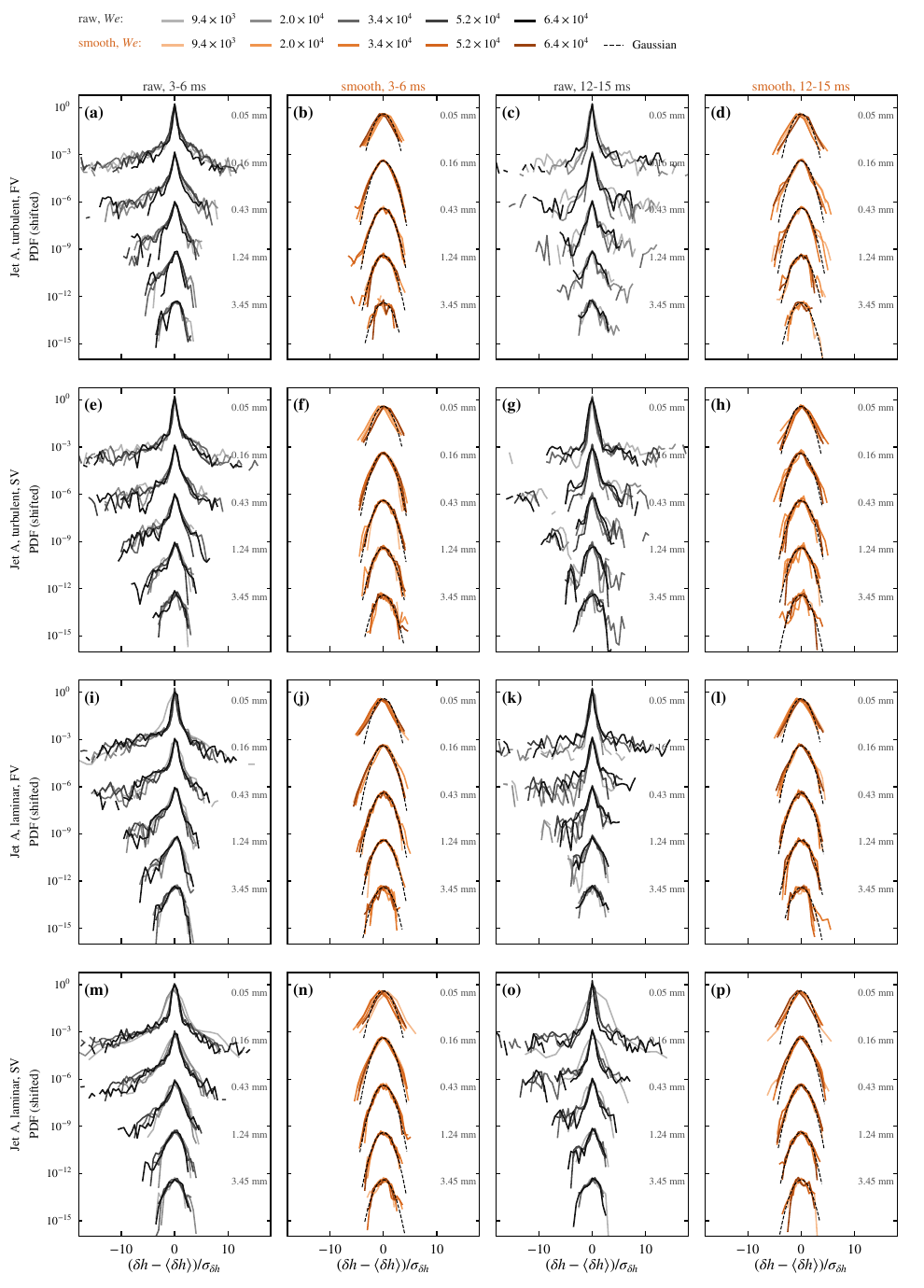}
\caption{\label{fig:S9}As Fig.~\ref{fig:S8}, for the Jet A jets.}
\end{figure}

\textit{Spatial PDFs} (Figs.~\ref{fig:S8} and \ref{fig:S9}). The PDFs for both liquids, both jets, both views and every $We$ are displayed. The raw PDFs have a narrow core and long tails at small $r$, mostly on the negative side, i.e., the interface rises gradually and then drops abruptly downstream (similar to the shape of Burgers shocks). The smooth PDFs are close to Gaussian. Once standardized, the PDFs of the five $We$ overlap approximately. In the first window ($3\le t\le6$~ms) the raw tails are densest, because the jumps are most numerous and in the last window ($12\le t\le15$~ms) they are sparser but reach further, and the raw flatness is accordingly higher ($F\propto1/n_J$; see \textit{Isolated jumps} above and \cite{bec_burgers_2007}). The smooth PDFs change only slightly between consecutive temporal windows, and the residual intermittency of the smooth part remains weak at all times and does not vanish completely as the spectrum approaches the KZ value.

\begin{figure}[!htbp]
\includegraphics[width=\linewidth,height=0.9\textheight,keepaspectratio]{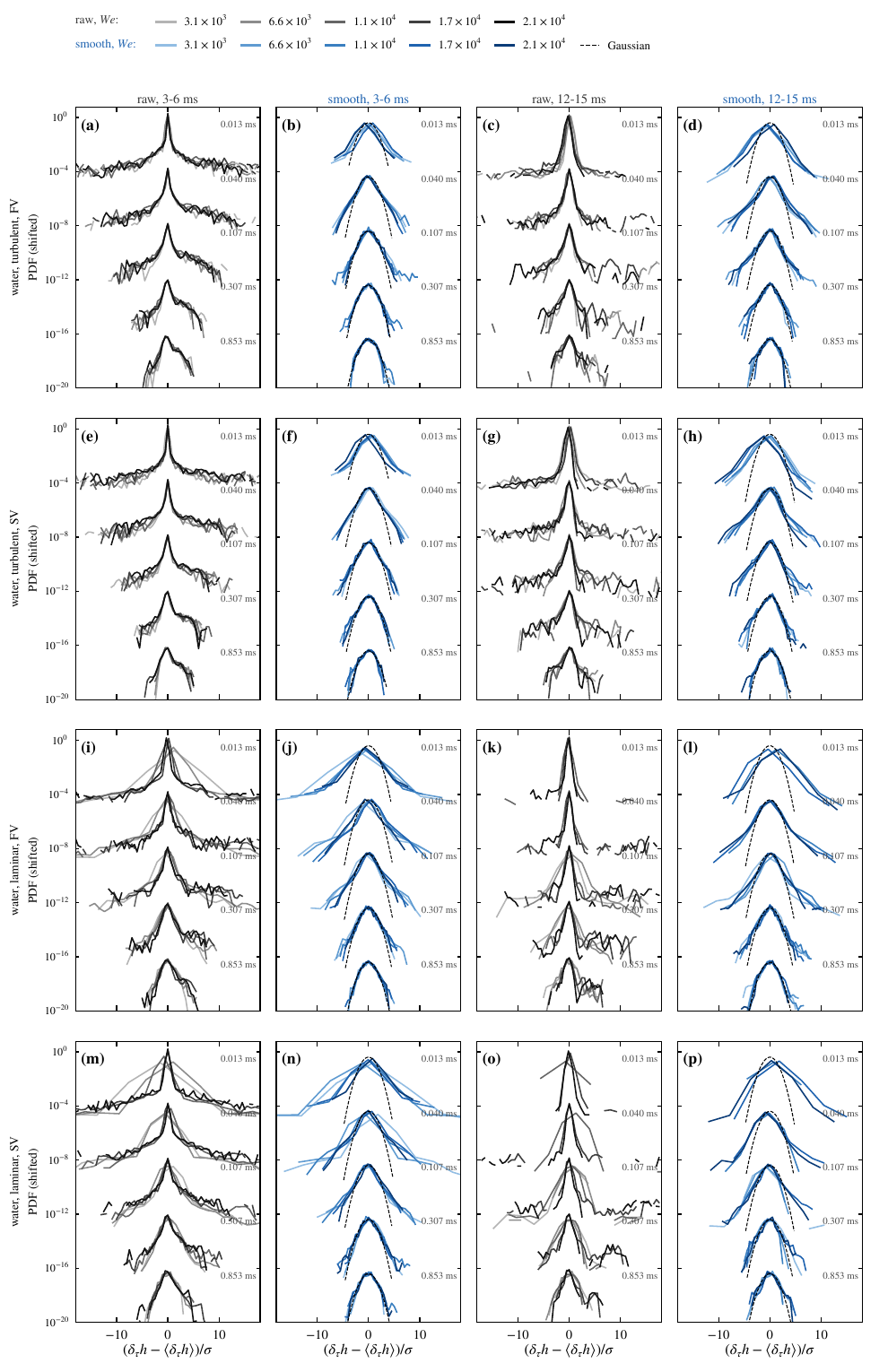}
\caption{\label{fig:S10}As Fig.~\ref{fig:S8}, for the temporal increments $\delta_\tau h$ at a fixed point of the water jets; consecutive lags $\tau$ (indicated) are shifted downward by $10^{4}$.}
\end{figure}

\begin{figure}[!htbp]
\includegraphics[width=\linewidth,height=0.9\textheight,keepaspectratio]{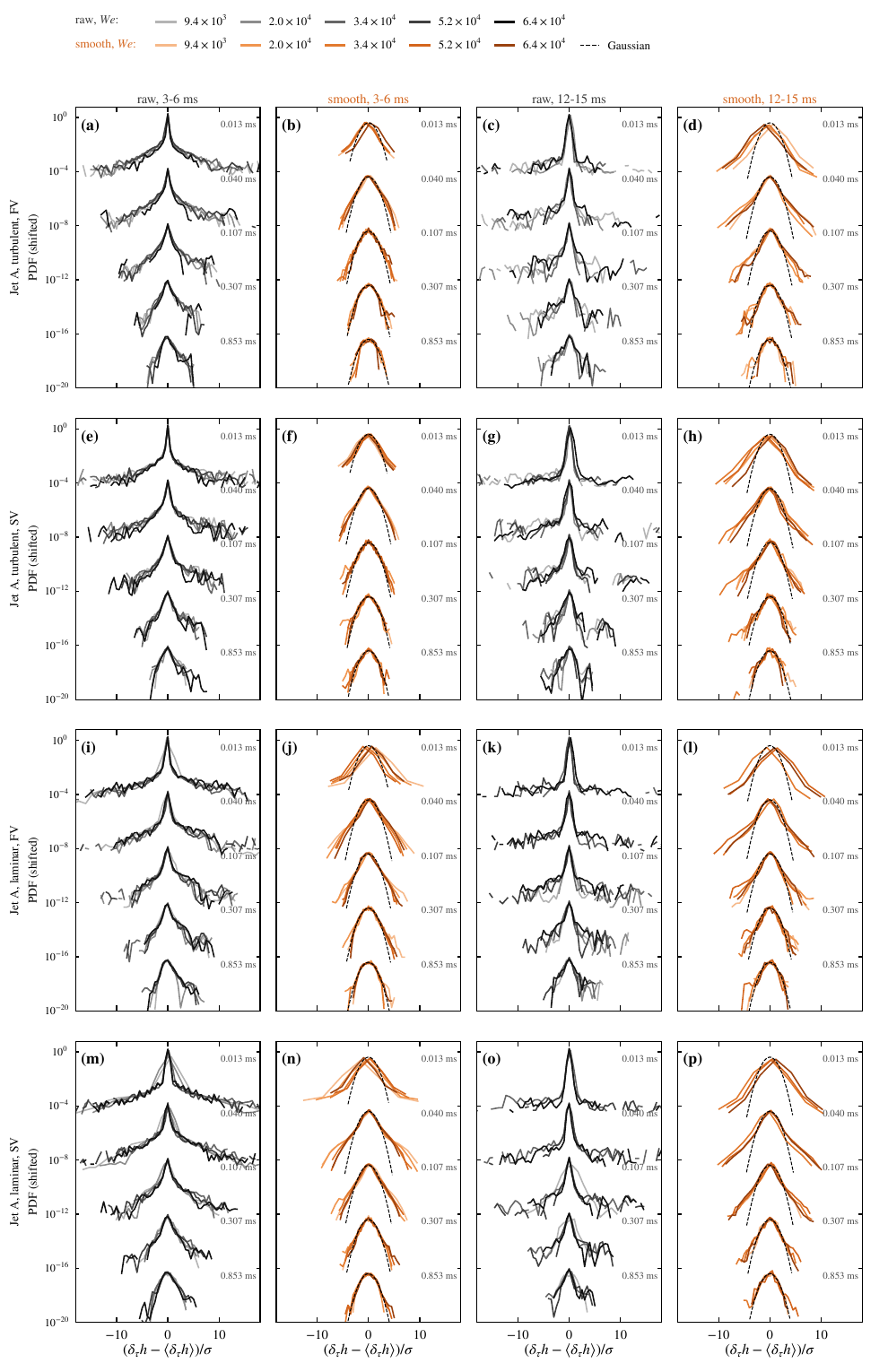}
\caption{\label{fig:S11}As Fig.~\ref{fig:S10}, for the Jet A jets.}
\end{figure}

\textit{Temporal PDFs} (Figs.~\ref{fig:S10} and \ref{fig:S11}). Statistics at a fixed point in time complement those in space, as in surface gravity wave turbulence \cite{nazarenko_lukaschuk_2010}. The raw temporal PDFs have a narrow core and long tails up to lags of about 0.3~ms, and the smooth ones are wider than Gaussian at the shortest lags, for the reasons given above, and close to Gaussian beyond about 0.3~ms. In the last window ($12\le t\le15$~ms) of the laminar jets, the two lowest $We$ are not plotted at the two shortest lags (0.013 and 0.040~ms) because the interface has slowed down so much that it moves by less than about one pixel over these lags.

\begin{figure}[!htbp]
\includegraphics[width=\linewidth,height=0.85\textheight,keepaspectratio]{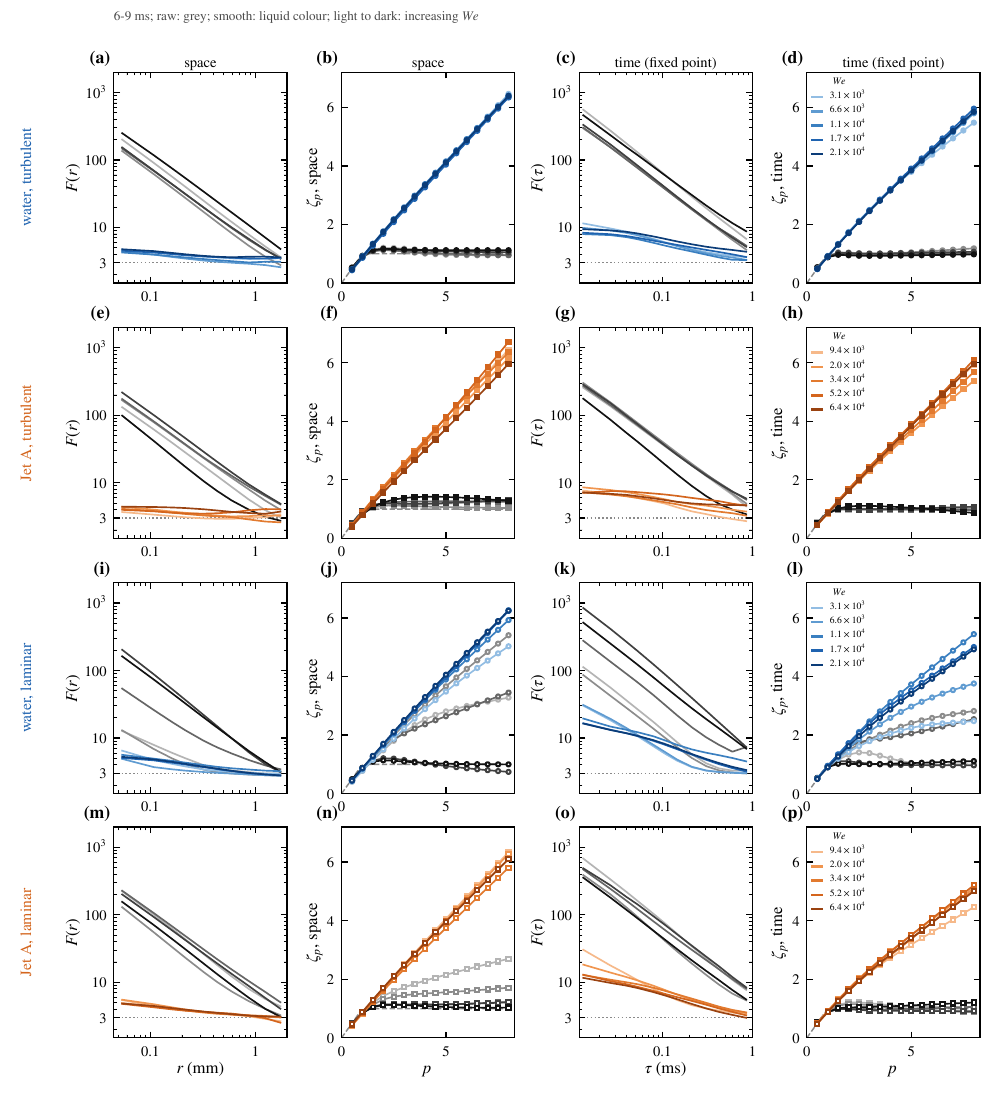}
\caption{\label{fig:S12}The four jets (rows) in $6\le t\le9$~ms, every $We$ separately (light to dark: increasing $We$; mean of the views): raw (grey) and smooth (liquid colour) statistics. Columns: flatness $F(r)$ and exponents $\zeta_p$ of spatial increments ($r\le2$~mm), flatness $F(\tau)$ and exponents $\zeta_p$ of temporal increments at a fixed point. Dotted: 3 (Gaussian); dashed: $\min(p,1)$.}
\end{figure}

\textit{The four jets in space and time} (Fig.~\ref{fig:S12}). In space, the raw flatness at $r=54~\mu$m is about $\sim 10^{2}$ and decreases as $r^{-1}$, and the raw exponents saturate near one, for every jet and $We$ except where jumps are rare: the laminar water jet at the two lowest $We$ ($F\approx13$) and, less markedly, the laminar Jet A jet at the lowest $We$, whose raw exponents keep growing with $p$ (Fig.~\ref{fig:S12}(j,n)). The smooth flatness is about 4--6 at the smallest $r$ and 3--4 beyond, and the smooth exponents grow almost linearly with $p$, for every jet and $We$. At a fixed point, the raw temporal increments carry the same signature: the flatness is of order $10^{2}$--$10^{3}$ at $\tau=13~\mu$s (one frame) and decreases approximately as $\tau^{-1}$, and the raw exponents saturate near one, because the jumps carried past the point produce temporal jumps. The smooth temporal exponents grow almost linearly, with $\zeta_2\approx1.6$--1.7, except for the laminar water jet, whose exponents bend at large $p$ (and $\zeta_2\approx1.4$--1.6 at the two lowest $We$). The smooth temporal flatness at the shortest lags is higher than in space, 7--12 for the turbulent and 12--30 for the laminar jets, and falls to 3--5 by $\tau\approx1$~ms.

\clearpage
\section{Limitations}\label{sm:limits}

(i) The flow is not stationary: exponents are measured in 3-ms windows during which the density of jumps changes by about 30\%. Wave-turbulence theory assumes a statistically stationary state sustained by a constant energy flux, and only a few experiments have followed growing or decaying wave turbulence \cite{deike_decay_2012,bedard_2013}; even in hydrodynamic turbulence, how the statistics of transient, growing or decaying flows depart from the stationary predictions remains an open question \cite{vassilicos_2015}. A transient state also offers no long record over which to average: the statistics here are ensemble averages over runs and short windows, which limits their convergence, in particular for the high-order moments. (ii) $h(x,t)$ is the projection of a three-dimensional surface onto one generatrix; overhangs appear as jumps, and the two views see different sides of a jet that the rectangular tube forces asymmetrically; the agreement of the two views suggests that the conclusions do not depend on the view. The jumps are projected singularities of the outermost edge, which originate from the steepening, overturning and pinch-off of the interface (Sec.~\ref{sm:interface}).

\end{document}